\documentclass[letterpaper]{article} 
\usepackage{aaai2027}  

\usepackage[hyphens]{url}  
\usepackage{graphicx} 
\usepackage{natbib}  
\usepackage{caption} 
\usepackage{times}
\usepackage{helvet}
\usepackage{courier}
\usepackage{algorithm}
\usepackage{graphicx}
\usepackage{natbib}
\usepackage{caption}
\usepackage{algorithmic}
\usepackage{tikz}
\usepackage{xcolor}
\usepackage{booktabs}
\usepackage{amsmath,amssymb}
\usetikzlibrary{positioning,arrows.meta,fit}
\usepackage{newfloat}
\usepackage{listings}
\DeclareCaptionStyle{ruled}{labelfont=normalfont,labelsep=colon,strut=off} 
\floatstyle{ruled}
\newfloat{listing}{tb}{lst}{}
\floatname{listing}{Listing}

\usepackage{booktabs}
\usepackage{tikz}
\usetikzlibrary{fit,backgrounds,arrows.meta}

\title{Neuroforecasting Advertising Liking with Predicted Brain Responses}
\author{
    Jigyasa Chand,
    Peeyoosh Keshava,
    Shivam Shivam
}
\affiliations{
    ZS Associates\\
    Bengaluru, India\\
    jigyasa.chand@zs.com, peeyoosh.keshava@zs.com, shivam.shivam@zs.com
}

\newcommand{\figorplaceholder}[3]{%
  \IfFileExists{#1}{\includegraphics[width=#2]{#1}}{%
    \fbox{\parbox[c][#3][c]{0.95#2}{\centering\textcolor{red}{[pending: \texttt{\detokenize{#1}}]}}}}}

\begin{document}

\maketitle

\begin{abstract}
Neuroforecasting uses brain responses measured in small groups to predict population-level outcomes, but it requires scanning people for every stimulus. Brain-encoding foundation models now predict fMRI responses directly from a stimulus, which could remove that requirement. We ask whether such predicted responses forecast audience response out of sample, and what they add beyond the stimulus features from which they are computed. Using TRIBE v2 on 646 Super Bowl advertisements (2016–2026), we forecast within-year audience liking for entire held-out years. Predicted cortical features improved on two controls known before airing, ad length and product category, in all 11 held-out years (Spearman $\rho$ .506 → .589) and placed 74\% of ads in the correct half of their year, with no scanning. Because the encoder computes its prediction from frozen text, audio and video features, it cannot contain stimulus information absent from those inputs. We therefore passed the same backbone features through identical pipelines. Under every well-regularized, capacity-matched reduction, neither block is more accurate, and 90\% intervals rule out an advantage larger than about .06 in $\rho$ for either side. Each block holds a small unique share of predictive information, but combining them does not improve the forecast. A semi-synthetic positive control shows the analysis would detect a unique brain contribution of partial $r \approx .30$ with 80\% probability, with no false positives. The signal is diffuse: random cortical partitions predict as well as an anatomical atlas. Predicted brain responses are a practical ready-made readout, not a source of information beyond their backbones. We distill our controls into a reusable protocol.
\end{abstract}


\section{Introduction}

Artificial neural networks optimised for high level tasks like object recognition in vision or next word generation in human language have also emerged as leading predictive encoding models of primate sensory and human brain cortices \citep{naselaris2011encoding,yamins2014performance,schrimpf2021neural}. We have recently seen new generation of neural fMRI encoders which are trained end to end on large naturalistic fMRI datasets. They use pretrained deep learning backbones such as LLMs, vision transformers or multimodal encoders to predict the whole brain (cortex as well as sub-cortex) to natural stimulus like movies, podcasts, etc. \citep{dascoli2025tribe,dascoli2026foundation}. Once trained on large datasets, the model can return the predicted brain responses for any new stimulus without any scanners required. This overcomes the limitations of the traditional neuroforecasting domain and thus invites for the applied use to treat the predicted response as a feature for forecasting. In neuroforecasting line of work, brain activity from small samples has predicted the aggregate \citep{knutson2018neuroforecasting} and population level market outcomes like music sales \citep{berns2012neural}, message effectiveness \citep{falk2012neural}, film and advertising success \citep{boksem2015brain,venkatraman2015predicting}. Predicted responses make neuroforecasting scanner-free, so it can scale to any number of stimuli. 
We tested this idea in two broad steps:
\textbf{Does scanner-free neuroforecasting work?} Every model is fitted on
other years and evaluated on a held-out year, so each forecast is for a Super Bowl the model has never seen. A neural signal is useful only if it adds to what is already known about an advertisement before it airs. Two such facts are free and themselves predict liking: the advertisement's length and its product category. Length is also partly carried by the predicted responses, because their time averages vary with advertisement length. Following the neuroforecasting literature, which asks whether neural measures predict beyond conventional ones
\citep{venkatraman2015predicting}, we therefore treat length and category as controls and test whether predicted brain responses add to them.
Second question is: \textbf {what does brain signal add}? Here the predicted response is a deterministic function of the backbone features (audio, video and text) which the fMRI encoder consumes. This means they cannot introduce new stimulus information which is absent from those input features. This narrows down our meaningful question. Can the encoder's representation, shaped by measured fMRI, act as a better inductive bias than the raw backbone features when we have only a few hundred stimuli to test on? A fair test was conducted which satisfied the below three conditions:
\begin{itemize}
    \item Comparing against features taken from encoder's own text, audio and video backbones.
    \item  Giving both sides comparable modeling capacity.
    \item Stating what effect sizes the evaluation test can detect.
\end{itemize}

Our contributions are listed below:
\begin{itemize}
  \item \textbf{Scanner-free, out-of-year neuroforecasting.} To best of our knowledge, we have conducted first evaluation of a pretrained brain-encoding model's predicted responses on an aggregate advertising outcome i.e., liking the advertisement in held-out years. Predicted brain features alone forecast liking in held-out years ($\rho = .357$), and they add to length and category in all 11 years ($\rho$ .506 to .589; median-split accuracy 67.7\% to 74.2\%), without any scanning at prediction time.
  \item \textbf{Backbone features-matched comparison.} We compared these features against the content features obtained from the encoder's own three backbones (text, audio and video), under six reductions, including two component budgets. We found neither one is significantly more accurate than other, and neither brain or content was ahead by more than about .06 in $\rho$. Each
  held a small non-shared unique part, but also combining them did not help. A semi-synthetic positive control showed which unique contributions this design would have detected.
  \item \textbf{A localization analysis with fixed decision rules.} We found that a random partition of the  cortex predicts, as well as an anatomical atlas. A pre-specified set of value-related regions is
  just ordinary, and visual systems contribute least.
  \item \textbf{A protocol} that can help to evaluate predicted-neural readouts from any of the foundation model. It includes a duration     confound that affects temporal features extracted from predicted time courses.
\end{itemize} 


\section{Related Work}

\paragraph{Brain-encoding models.}
Encoding models map stimulus features to measured responses \citep{naselaris2011encoding}.
Task-optimized networks became leading models of ventral visual cortex
\citep{yamins2014performance} and of the language network \citep{schrimpf2021neural}. Recent
multimodal encoders combine frozen foundation-model backbones with a learned mapping to
whole-brain fMRI and generalize to new naturalistic stimuli \citep{dascoli2025tribe,dascoli2026foundation}.
Work on model- brain alignment asks how well models predict the brain. We ask the converse
question: what a model's predicted brain adds downstream, relative to the model's own inputs.

\paragraph{Neuroforecasting.}
Measured neural responses from small samples have forecast aggregate outcomes beyond self-report
\citep{falk2012neural,berns2012neural,knutson2018neuroforecasting}. For advertising, ventral
striatal activity explained market response beyond traditional measures
\citep{venkatraman2015predicting}. Brain responses to movie trailers predicted box-office success
\citep{boksem2015brain}, and the reliability of neural responses across viewers tracked audience
preferences \citep{dmochowski2014audience}. These studies require scanning participants for every
stimulus. Predicted responses remove that requirement, but they also inherit the information limits
we formalize below.

\paragraph{Predicted-neural features downstream.}
Two concurrent studies use TRIBE-family predicted responses as downstream features. \citet{sahu2026tribereplay} report a
null result for TRIBE-predicted signals as predictors of YouTube replay heatmaps. Closest to our question, \citet{rodrigues2026predicted} compares TRIBE~v2's predicted cortical responses with the model's own V-JEPA~2 visual backbone for forecasting video memorability. The winner reverses across datasets: the backbone is better on Memento10k and the predicted responses on VideoMem. They conclude that predicted-brain features are a dataset-specific representation rather than a domain-general prior. They also find that predicted response dynamics add nothing beyond the time average, as we do. Our design differs in two ways. The content side receives all three of the encoder's backbones, not only the visual one, and both sides are matched in capacity under several reductions.


\section{Problem Setup}
\label{sec:setup}

Let $x$ be a stimulus (an advertisement video) and $y$ an outcome (its liking score). A multimodal brain encoder first passes $x$ through three frozen pretrained networks, its backbones, one per modality:
\[
b=\phi(x)=\big(\phi_{\text{text}}(x),\,\phi_{\text{audio}}(x),\,\phi_{\text{video}}(x)\big).
\]
Each component is a time-resolved sequence of feature vectors: the
embedding of each word of the transcript, and of each short audio and
video segment, taken from fixed intermediate layers of the backbone.
Here $b$ is therefore exactly the input that the encoder's learned head
receives, and it uses no brain data. The head $g$, trained on measured
fMRI, then maps $b$ to a predicted cortical response,
$z = g(b)\in\mathbb{R}^{T\times V}$, with $T$ time points and $V$
cortical vertices.

\paragraph{Proposition (information bound).}
Here, $z$ is a deterministic function of $b$, the variables form a Markov chain 
$y \leftarrow x \rightarrow b \rightarrow z$. Therefore, we can say that $I(y;z)\le I(y;b)$. For any loss, therefore, the
Bayes risk of predicting $y$ from $z$ is at least the Bayes risk of predicting it from $b$.

This proposition bounds the predicted response by the \emph{full}, time-resolved backbone features.
Below two consequences shape our experiment design.

\paragraph{The question is statistical, not informational.}
Two properties could still let $z$ forecast better than $b$ when the sample is finite. First of all,
$g$ was trained to emphasize stimulus dimensions that ultimately drive the cortical responses, which
acts as a prior. Second, $g$ compresses its input. At each time point it projects the 11,008 backbone
dimensions (text 6,144, audio 2,048, video 2,816) to 1,152, passes them through a transformer, and reads out all 20,484 cortical vertices linearly from a single 2,048-dimensional latent. The predicted response is therefore spatially structured and has at most 2,048 independent directions, even though it spans more vertices than its input has dimensions. Both properties concern estimation, not information. Therefore, for the same reason, a ``unique
contribution'' of either block in a finite sample measures a difference in how the blocks are estimated, and not a source of information that the other block cannot reach.

\paragraph{Pooling breaks the bound in principle.}
Our content features baseline uses one time-pooled vector per stream for text, audio and video separately, $\bar b$. The encoder applies $g$ to
time-resolved $b$ and only then averages over time. Therefore, a nonlinear $g$ can very well retain the temporal
information that $\bar b$ discards. This comparison of time-averaged $\bar z$ with $\bar b$ is thus, if at all,
tilted in favor of the neural side.

\paragraph{Hypotheses.} 
We move forward with the following hypothesis in mind for the experiment:
\begin{itemize}
    \item \textbf{H1}:predicted brain features improve out-of-year forecasts beyond the controls known before airing, advertisement length and the category the advertisement falls into.
    \item \textbf{H2}:predicted brain features outperform backbone matched content features at a matched capacity. 
    \item \textbf{H3}:combining predicted brain features and backbone matched content features improves on either alone, because each could carry the predictive information other might be lacking.
    \item \textbf{H4}:the forecasting signal is concentrated in value-related cortex as backed by the neuroforecasting literature.
\end{itemize}

\section{Data and Method}

\begin{figure*}[t]
\centering
\resizebox{\textwidth}{!}{%
\begin{tikzpicture}[
    font=\footnotesize,
    box/.style={draw, rounded corners=2pt, align=center, text width=2.15cm,
                minimum height=8mm, inner sep=2pt, fill=white},
    head/.style={box, fill=gray!22, thick},
    arr/.style={-{Latex[length=1.8mm]}, semithick},
    title/.style={font=\small\bfseries, anchor=south west, align=left, inner sep=1pt}]

\node[box, text width=2.1cm] (video) at (-0.4,0) {Advertisement\\video $x$};

\node[box] (txt) at (2.9, 1.0)  {Llama-3.2-3B\\(text)};
\node[box] (aud) at (2.9, 0.0)  {w2v-BERT 2.0\\(audio)};
\node[box] (vid) at (2.9,-1.0)  {V-JEPA 2\\(video)};
\node[draw, dashed, rounded corners=2pt, inner sep=3pt, fit=(txt)(aud)(vid)] (bb) {};
\node[font=\footnotesize, below=1pt] (bblab) at (bb.south) {backbones $b=\phi(x)$};
\node[head] (g) at (6.0, 1.0)   {TRIBE v2 head $g$\\(trained on fMRI)};
\node[box]  (z) at (8.9, 1.0)   {predicted cortex\\$z=g(b)$\\$T\times 20{,}484$, 1\,Hz};

\node[box] (ta)   at (12.2, 1.0) {time-average,\\length-residualize};
\node[box] (sys)  at (15.1, 1.0) {22 systems,\\PLS ($\le$4 each)};
\node[box] (mp)   at (12.2,-1.0) {mean-pool $\bar b$\\(11,008 dims),\\length-residualize};
\node[box] (mr)   at (15.1,-1.0) {matched\\reductions\\(6 variants)};
\node[box] (base) at (18.1, 0.0) {length + category\\controls, then\\PLS on residual};
\node[box, text width=1.7cm] (out) at (20.9, 0.0) {liking forecast\\(held-out year)};

\begin{scope}[on background layer]
  \node[draw, rounded corners=4pt, fill=gray!6, inner sep=6pt,
        fit=(bb)(bblab)(g)(z)] (M1) {};
  \node[draw, rounded corners=4pt, fill=blue!4, inner sep=6pt,
        fit=(ta)(sys)(mp)(mr)(base)] (M2) {};
\end{scope}
\node[title] at (M1.north west) {Model 1: brain-encoding model (TRIBE v2)\\
  \normalfont\footnotesize\itshape pretrained on fMRI, used frozen; never sees liking data};
\node[title] at (M2.north west) {Model 2: liking forecast\\
  \normalfont\footnotesize\itshape fitted to liking on training years only};

\draw[arr] (video) -- (bb.west |- video);
\draw[arr] (bb.east |- g) -- (g);
\draw[arr] (g) -- (z);
\draw[arr] (z) -- (ta);
\draw[arr] (ta) -- (sys);
\draw[arr] (sys) -| (base);
\draw[arr] (bb.east |- mp) -- node[below, font=\scriptsize, pos=0.45]
           {content arm: same backbones, bypasses $g$} (mp);
\draw[arr] (mp) -- (mr);
\draw[arr] (mr) -| (base);
\draw[arr] (base) -- (out);
\end{tikzpicture}}
\caption{Two-model design. Model~1, the pretrained brain-encoding model
TRIBE~v2, is used frozen to turn each advertisement into a predicted
cortical response; it never sees liking data. Model~2, the forecasting
model, is the only part fitted to liking, with every outcome-dependent
step fitted on training years only. The neural arm and the content arm
start from the same three backbones and pass through the same
standardization, length residualization, supervised reduction and
second stage; they differ only in the learned head $g$ (shaded), which
the content arm bypasses by pooling and reducing the backbone features
directly.}
\label{fig:design}
\end{figure*}
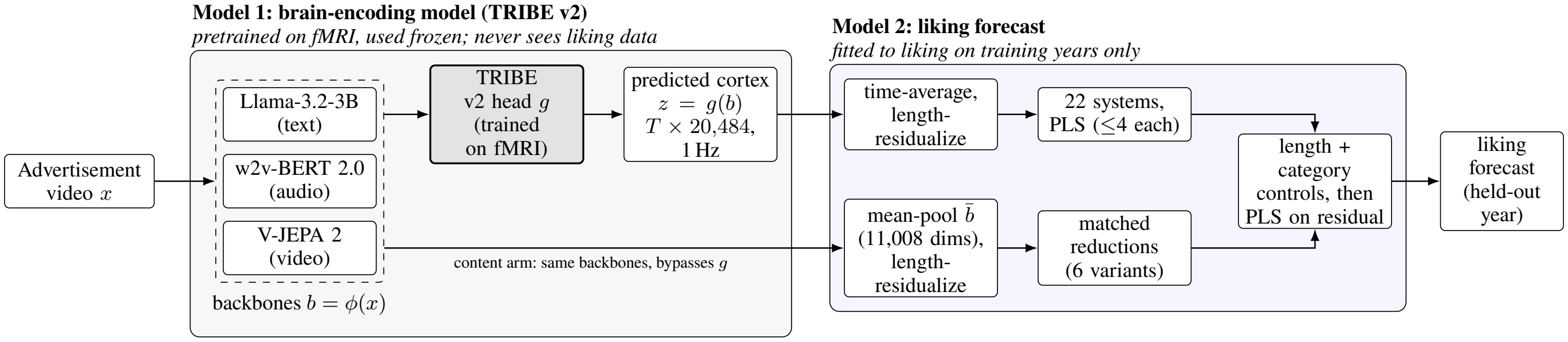

\paragraph{Stimuli and outcome.}
The dataset comprises a total of 646 Super Bowl advertisements which were aired from the year 2016 to 2026 during official Super Bowl event, with 50 to 63 ads per year. This is about 98.6\% of the 655 advertisements which were rated on the USA Today Ad Meter. The USA Today Ad Meter is an annual online rating platform launched in 1989 that measures public opinion on Super Bowl commercials. For the remaining 9 advertisements, no copy of the exact aired spot could be found online. We have used only the aired version of the advertisements that raters saw when providing the rating. Each ad video was matched to its score by brand and title. The median length is 30\,s (ranging from 10 to 171\,s). Product category to each advertisement was assigned from the brand with a fixed rule (total of 11 categories).
The outcome is the USA Today Ad Meter score  \citep{admeter} which is the mean rating from an opt-in panel (U.S. residents aged 18 and older) that rates each spot seeing its aired version. Ratings used a 1–10 scale through 2024 and a 1–5 scale from 2025, so we standardized liking within each year. The final task is therefore to rank these advertisements within a Super Bowl from highest to lowest.

\paragraph{Predicted brain features.}
We used TRIBE v2, Meta's brain-encoding model, which returns a predicted response of size $T\times20{,}484$ cortical vertices at 1\,Hz. We have built the predicted features in five steps for any given stimuli:
\begin{enumerate}
  \item Average each vertex over time. 
  \item Standardize each vertex within that year.
  \item Remove the linear effect of advertisement length from each of the 20,484 vertices. The slopes are then fitted only on the
    training years. And then applied to both training and held-out advertisements.
  \item Group the vertices into the 22 systems derived from the Glasser parcellation \citep{glasser2016multi}.
  \item Within each of these 22 systems, apply  the supervised partial least squares (PLS) regression \citep{wold2001pls}
    against the liking score. The number of output components is the system's rounded effective dimension
    $(\sum_j\lambda_j)^2/\sum_j\lambda_j^2$, bounded to $[1,4]$.
\end{enumerate}
This yielded us about 68 features (66--69 across folds) in total.

\paragraph{Backbone-matched content features.}
Text features were obtained from TRIBE~v2's own: each word of its word-level transcript embedded by Llama-3.2-3B \citep{grattafiori2024llama3} with up to 1,024 words of preceding context, using two-block rule, following its configuration. Each stream has two blocks: the mean of the layers from
half to three-quarter depth, and the mean of the layers from three-quarter depth to the top. 
Audio (w2v-BERT 2.0; \citealp{seamless2023}) and video (V-JEPA~2; \citealp{assran2025vjepa2})
features are also read from TRIBE~v2's own feature cache and then combined with the encoder's own layer aggregation using the same two-block rule. A total of 43 silent advertisements were without any speech part. These carry a zero text vector, the encoder's default for missing input. We also verified on a test advertisement that this reproduces the encoder's extractor output exactly.
Each stream is then averaged over the advertisement, giving 11,008 dimensions (audio 2,048, video 2,816, text 6,144). Time-pooling here is therefore the \emph{only} difference between the content
features and what the fMRI encoder itself receives. Content also passes through the same within-year
standardization then length residualization and second stage as the neural features
(Figure~\ref{fig:design}).

\paragraph{Capacity matching.}
The per-region cap gave the neural block about 68 columns, while per-stream PLS gave content block about 10. To make the comparison fair between neural and content, we reduced the content in five further ways:
\begin{enumerate}
  \item Per-stream PLS in which components were chosen by inner cross-validation (up to 10). We called this the flexible budget.
  \item A random partition of the 11,008 content dimensions into 22 groups of 500-501, and each reduced
    by four-component PLS (total 88 columns). This mirrors the neural pipeline's structure exactly. We
    scored the averaged prediction of five partitions, and 20 partitions individually.
  \item A random projection to 68 columns.
  \item A single flat PLS to 69 components.
  \item A flat PLS grid from 4 to 88 components, applied to both blocks.
\end{enumerate}
Also as a control on the neural side, we replaced the anatomical systems with a random 22-way partition of the vertices.

\paragraph{Forecasting model and validation.}
Liking scores are first regressed on length and category. A PLS regression of this reduced block on the controls residual is then added, where one to eight components were chosen by inner leave-one-training-year-out
validation. We validated by leave-one-year-out (LOYO): 11 folds from the 11 years, each holding out one Super Bowl year. Every quantity that touches the outcome is then estimated on training years only: length slopes, category coefficients, PLS directions and component counts. The primary metric here is the Spearman $\rho$, averaged in the 11 held-out years. We also reported additional metrics of AUC and accuracy for classifying advertisements above versus below the within-year median.

\paragraph{Statistical inference.}
All comparisons are paired across the 11 held-out years. For the per-year difference $d_y$ between the two models, we report the mean, a 95\% percentile bootstrap interval (2,000 resamples of years), a two-sided exact Wilcoxon signed-rank test, and the number of years with $d_y>0$. We report the difference as significant when $p<.05$. Percentile intervals from 11 values tend to be narrow, so in some cases an interval excludes zero while $p\ge.05$; we then do not treat the difference as established. H1 to H4 are our primary comparisons. The additional reductions, budgets and fusion arms are robustness checks and are reported descriptively. For head-to-head comparisons of neural and content we have also reported 90\% intervals. Their endpoints bound the largest advantage either side could plausibly have
\citep{lakens2017equivalence}.

\paragraph{Unique contribution.}
A block's contribution is its out-of-fold increment over the controls,
$\hat y_{\text{base}+A}-\hat y_{\text{base}}$. The unique contribution of $A$ given $B$ is the
partial Spearman correlation between $A$'s contribution and the controls residual of $y$, controlling for $B$'s contribution. We report it with a 95\% interval from a bootstrap that resamples whole years.
To express a partial correlation $r$ on the scale of forecasting accuracy, we use the standard update for adding a predictor to a model with correlation $R$ where $R$ is the $\rho$ of the model receiving the block (e.g. $R$ = .589 for content beyond neural):
\[
R'=\sqrt{R^2+(1-R^2)\,r^2}.
\]
The implied gain $R'-R$ is approximate, because here our correlations are rank-based.

\paragraph{Positive control and bounds.}
We generate semi-synthetic outcomes to check what the unique-contribution analysis can detect
\[
\tilde y = a\,\hat y_{BC} + \lambda u + \sigma\varepsilon .
\]
Here $\hat y_{BC}$ is the real out-of-fold prediction of the controls plus content model and
$\varepsilon$ is the Gaussian noise. The direction $u$ lies in the neural features and it is uncorrelated with the top 50 content principal components, length, category, year and
$\hat y_{BC}$. It is built without using the outcome. The weights $a$ and $\sigma$ reproduce the
real correlation between $\hat y_{BC}$ and liking scores, and $\lambda$ here sets a target partial correlation
$\rho_u$ of $u$ with $\tilde y$.

For the two main directions ($u_{\text{easy}}$ and $u_{\text{hard}}$) we use $\rho_u\in\{0,.05,\dots,.40,.50\}$, and for the sensitivity variants $\rho_u\in\{0,.20,.30\}$ (plus .40 for the flexible budget), with 200 outcomes per level.
A unique contribution counts as detected only when its implied gain is at least .031, a pre-set threshold, which is the minimum detectable effect (80\% power, two-sided $\alpha=.05$) of our most precise paired comparison. We then report the detection rate, the false-positive rate at $\rho_u=0$, and $\text{MDE}_{80}$, the smallest $\rho_u$ detected in 80\% of draws.
Sensitivity variants use a diffuse direction $u$, 20 or 100 content components, and the flexible budget, for 6,600 full-pipeline runs in total (Appendix~\ref{app:posctrl}). The protocol, code and
decision rules were fixed beforehand, and their files hashed, before the first run.

\paragraph{Pre-specified localization test.}
We fixed both the hypothesis and the decision rule for H4, before running any analysis. The test asked whether three cortical value-related systems can forecast liking better than every other three-system set with the same number of feature columns (969 alternatives). The three value systems are orbitofrontal
and polar frontal cortex; anterior cingulate and medial prefrontal cortex; and insular and frontal opercular cortex. 
H4 is counted only if the value set ranks in the top 5\% and the positive is there in at least 9 of 11 years.


\begin{table}[t]
\centering\footnotesize
\setlength{\tabcolsep}{2.6pt}
\begin{tabular}{@{}lrcccl@{}}
\toprule
Model & Cols & $\rho$ & AUC & Acc. & $\Delta\rho$ (yrs) \\
\midrule
Length only & 1 & .466 & .709 & 56.6 & \\
Neural only & 68 & .357 & .684 & 62.5 & \\
Controls (length + category) & 12 & .506 & .744 & 67.7 & \\
\midrule
+ predicted-neural & 80 & .589 & .798 & 74.2 & +.083 (11/11)$^*$ \\
+ content, $k\le4$ & 22 & .574 & .783 & 70.1 & +.068 (8/11)$^*$ \\
+ content, CV & $\approx$19 & .598 & .804 & 72.2 & +.092 (9/11)$^*$ \\
+ neural $\to$ content, CV & -- & .612 & .814 & 73.6 & +.106 (11/11)$^*$ \\
\bottomrule
\end{tabular}
\caption{Out-of-year forecasts of within-year liking ($n=646$; means over 11 held-out years). Cols counts all columns, including the 12 of the controls.
Accuracy is the percentage of advertisements placed in the correct half of their year (chance 50).
$\Delta\rho$: gain over the controls, with years improved. $^*$Wilcoxon $p<.05$ (neural $p=.001$,
95\% CI [.051, .118]; content $k\le4$ $p=.019$; content CV $p=.010$; combined $p=.001$).}
\label{tab:main}
\end{table}


\section{Results}

\subsection{H1: Scanner free forecasts improve beyond length and category}

\begin{figure}[t]
\centering
\figorplaceholder{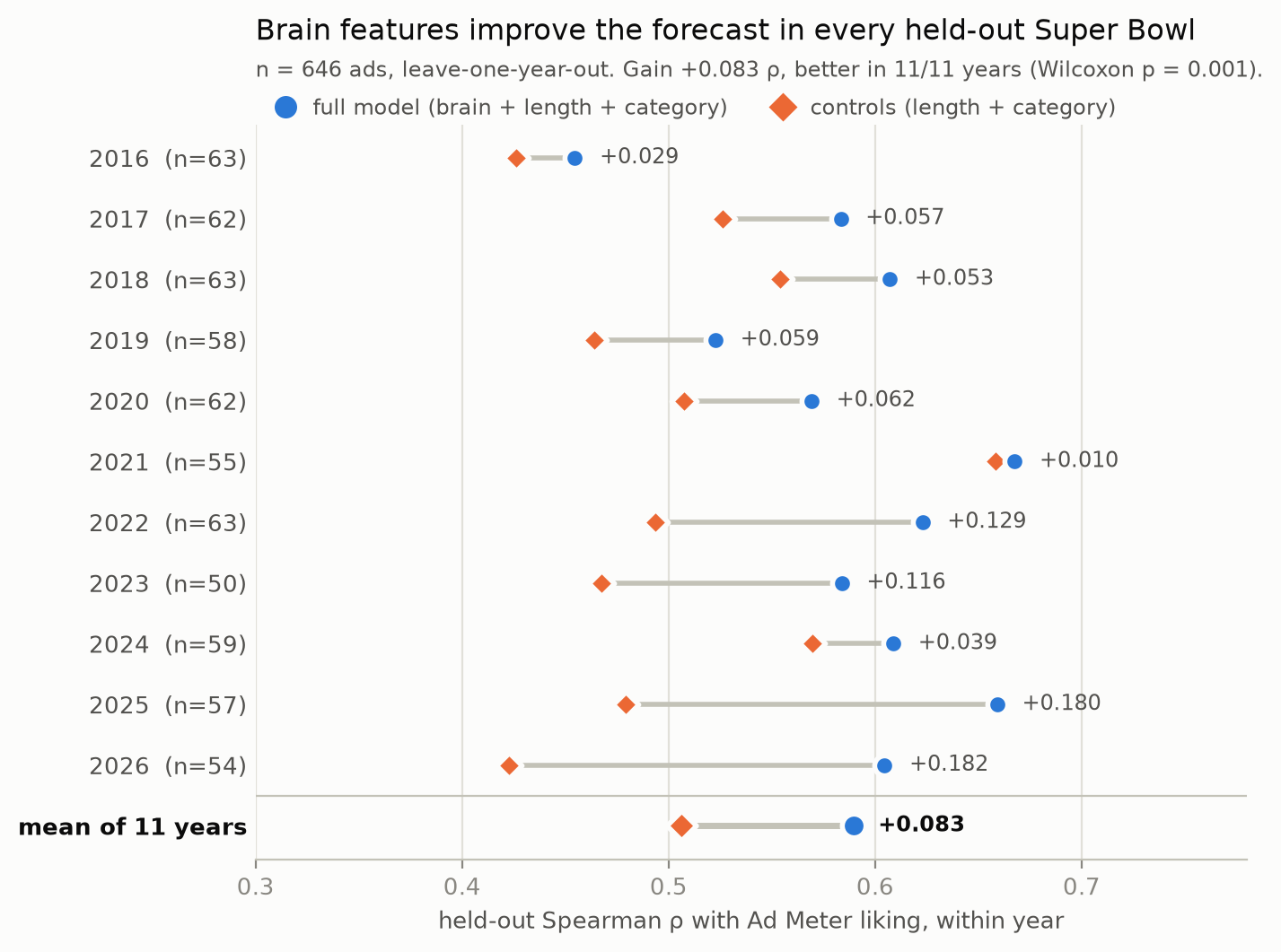}{\columnwidth}{3.6cm}\\[4pt]
\figorplaceholder{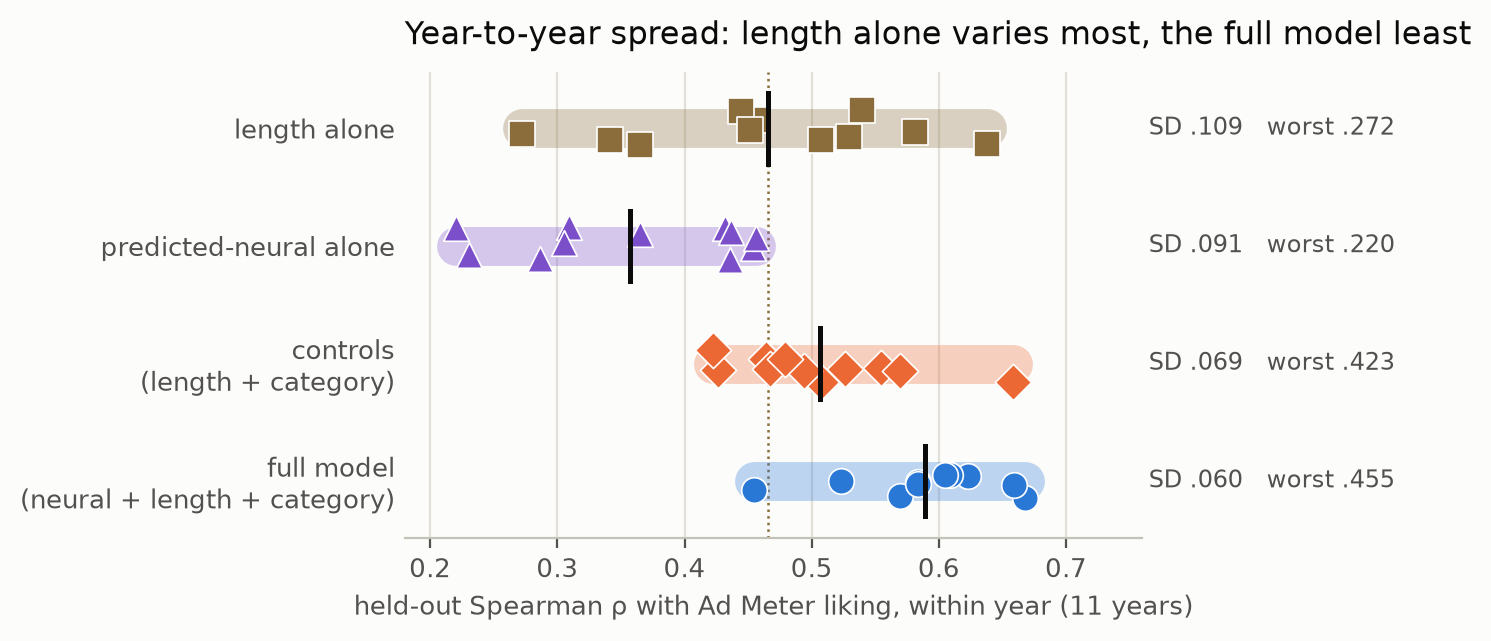}{\columnwidth}{2.2cm}
\caption{Top: within-year $\rho$ for the controls (length and category) and
the full model with its predicted-neural features, in each held-out Super Bowl
year; the neural increment is positive in all 11 years. Bottom: the 11 yearly
values of each model, with their mean (black bar), SD and worst year; the
dotted line marks the mean of length alone. Length alone varies most from year
to year and the full model least. Year-to-year variability was not a
pre-specified test.}
\label{fig:perfold}
\end{figure}

Length alone is the strongest single predictor ($\rho=.466$, against $.357$ for the neural features alone), but also the least steady (Figure~\ref{fig:perfold}, bottom). It ranges from $.272$ (2016) to $.638$ (2021) and has fallen every year since 2021, to $.341$ in 2026 (SD across years $.109$). The neural features alone, with length removed from every vertex, also forecast liking in held-out years, but more weakly, so they are best read as an increment to length (Table~\ref{tab:main}). Added to length alone, they improve the forecast in 10 of 11 years ($+.110$, 95\% CI $[.071, .149]$, $p=.002$), with gains of $.14$ or more in the three years in which length was weakest (2016, 2025 and 2026). When added to length and category, $\rho$ rises from .506 to .589. The gain
is +.083 (95\% CI [.051, .118]; SD of the gain across years .059), positive in all 11 held-out years ($p=.001$, the smallest attainable with 11 folds). And AUC is .798 and median-split accuracy is 74.2\% which completes the picture.

The gain ranges from +.010 (2021) to +.182 (2026) (Figure~\ref{fig:perfold}). The full model's
$\rho$ ranges from .455 (2016) to .668 (2021), and 9 of 11 years reach 70\% accuracy or more. The year-to-year SD of its $\rho$ ($.060$) is the smallest of the models in Figure~\ref{fig:perfold}, and its worst year is close to the average year of length alone. With 11 years, only its difference in SD from length alone is resolvable (95\% CI $[.019, .072]$), and we report it descriptively. It also survives adding each brand's previous Ad Meter record to the controls: +.056 (95\% CI [.036, .078]), 11 of 11 years, $p=.001$. The gain also holds when every model is trained only on earlier Super Bowls and tested on the next one (expanding window, test years 2018-2026): $+.091$ (95\% CI [.054, .127]), 8 of 9 years, $p = .008$, and $+.103$ (8 of 8 years) once at least three years are available for training (Appendix~H). Abstaining on the advertisements nearest the middle of its ranking raises accuracy monotonically, to 84.1\% at 40\% coverage (Appendix E). Therefore, overall H1 is supported.

\subsection{H2: No established advantage over matched content}

\begin{figure}[t]
\centering
\includegraphics[width=\columnwidth]{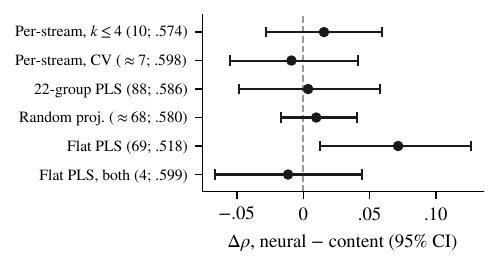}
\caption{Head-to-head difference between predicted-neural and content forecasts under each content
reduction, with 95\% bootstrap intervals over years. Labels give content columns and content
$\rho$; the neural block scores $\rho=.589$ (.587 under flat 4-component PLS). No difference is
significant ($p\ge.067$). Only the flat 69-component interval excludes zero, where content overfits
and does not improve on the controls.}
\label{fig:h2h}
\end{figure}

Content built from the same backbones (text, audio and video) also improved on the controls of length and category (Table~\ref{tab:main}). Under the restricted budget it reaches .574, a gain of +.068 (95\% CI [.021, .127], $p=.019$). And under the flexible budget it reaches .598, a gain of +.092 ([.038, .154], $p=.010$). Individually, the streams
reach .516--.572; video is the strongest and text the weakest. Both blocks therefore beat the controls.
The neural block's improvement is very consistent as its gain is positive in all 11 held out years. However, the content gains are less consistent under the principal per-stream reductions. It improves in 8/11 years under restricted budget and 9/11 years under the flexible budget, although some alternative reductions in content block also improve in all 11 years. This establishes consistent neural increment over the controls, but does not mean greater accuracy than matched content features. 
Neither beats the other (Figure~\ref{fig:h2h}). The head-to-head difference is +.016 for the neural
side under the restricted budget (95\% CI [$-$.028, .059], $p=.41$) and $-$.009 under the flexible
budget ([$-$.056, .041], $p=.83$). When content has same pipeline structure as neural (22 groups, 88 columns), it scores .586 and the difference is +.004 ([$-$.049, .058], $p=.90$). Across
20 individually scored partitions, content averages $.580\pm.006$ and the difference
$+.010\pm.006$; none of the 20 reaches $p<.05$. The point estimates have no consistent sign: the
neural block is nominally ahead at $k\le4$, at matched capacity, under random projection and in all
20 partitions, while content is nominally ahead under the flexible budget and at four flat components.

The 90\% intervals help bound how large either advantage could be. At the restricted budget they exclude
a neural advantage larger than .052 in Spearman correlation and a content advantage larger than .022. Across the
well-regularized reductions, neither side can be ahead by more than about .06 (Appendix~\ref{app:capacity}). This bound matters because the head-to-head comparison is the less
sensitive test: in the positive control (Section~\ref{sec:h3}), it detected an injected unique
signal 80\% of the time only near .45 (interpolated), against .30 for the unique-contribution analysis. The head-to-head difference also remains non-significant under
forward-only validation ($+.042$, $p = .16$, at $k \le 4$; $+.019$,
$p = .25$, under the flexible budget; Appendix~\ref{app:forward}),
although the neural block is nominally further ahead there. We
therefore do not find sufficient evidence supporting H2.

\begin{figure}[t]
\centering
\includegraphics[width=\columnwidth]{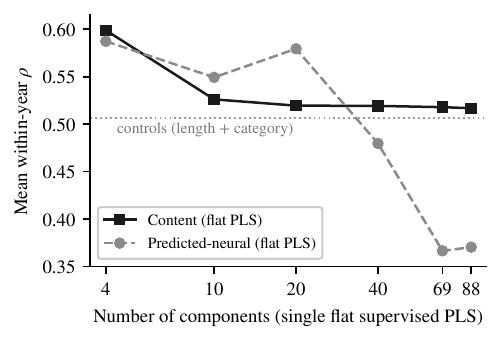}
\caption{Both representations reduced by a single flat supervised PLS. Both peak near four
components; the predicted-neural block overfits more severely as components grow.}
\label{fig:flat}
\end{figure}

\paragraph{Regularization, not column count, decides the comparison.}
With a single flat PLS, both blocks peak at four components and decline beyond it
(Figure~\ref{fig:flat}). At four components both are at level ($-$.012, $p=.77$). At 69--88
components, the neural block degrades far more (to .37 against content's .52), because many more vertices enter the same unstructured fit.
The same 88 content columns score .586 as 22 regularized blocks but .517 as one flat fit. Content ranges from .518 to .599 across reductions, a spread larger than any head-to-head gap. A comparison that handicaps one side's reduction can therefore manufacture a winner in either direction.

\subsection{H3: Small unique parts, no gain from combining}
\label{sec:h3}

\begin{table}[t]
\centering\footnotesize
\setlength{\tabcolsep}{3pt}
\begin{tabular}{@{}lcc@{}}
\toprule
 & $k\le4$ & CV \\
\midrule
Neural beyond content & .218 [.159, .286] & .154 [.089, .226] \\
\quad implied $\Delta\rho$ & +.027 & +.013 \\
\quad no-signal null: mean (max) & .069 (.187) & .030 (.125) \\
Content beyond neural & .173 [.113, .247] & .225 [.149, .314] \\
\quad implied $\Delta\rho$ & +.016 & +.027 \\
Corr.\ of contributions & .47 & .57 \\
\midrule
Pos.\ control: $\text{MDE}_{80}$ & .30 (.34 diffuse) & .35 \\
Pos.\ control: false-pos.\ rate & 0\% & 0\% \\
\bottomrule
\end{tabular}
\caption{Unique contribution of each block beyond the other: partial correlation with 95\%
year-bootstrap interval, and the gain in $\rho$ it implies. The null row gives neural partials in
simulations with no unique neural signal. Positive-control rows give the smallest injected unique
partial detected in 80\% of simulations, and the detection rate when none is injected.}
\label{tab:unique}
\end{table}

Each block holds a small share of predictive information that the other lacks (Table~\ref{tab:unique}).
Beyond content at the restricted budget, the neural partial is .218 (95\% CI [.159, .286]). This is above every no-signal run, but its implied gain (+.027) is below the .031 detection threshold: a real but small unique part. And the content partial is .173 ([.113, .247]), beyond neural. Under the flexible budget the order reverses
(.154 and .225). 

Here, 0 is the wrong reference point for these numbers. Estimating these two blocks separately produces positive partials even when neither holds unique information. In the positive control's no-signal simulations, the neural partial averaged .069 and it never exceeded .187, so the observed .218 lies above all 200 of them. The content partial likewise exceeds every no-signal run for content (maximum
.110, from the content-side simulations; that design had little power, but its no-signal runs are still a valid null). However, both unique parts are small. They imply gains of only .013 to .027 in $\rho$, and
the two blocks' advertisement-level contributions correlate at .47 to .57, against .95 to 1.00 between alternative neural representations.

By Section~\ref{sec:setup}, these unique parts cannot contain information about the advertisement that the backbones lack. They only reflect what each pipeline extracts: its compression, or the temporal structure that the fMRI encoder retains before averaging.

\begin{figure}[t]
\centering
\figorplaceholder{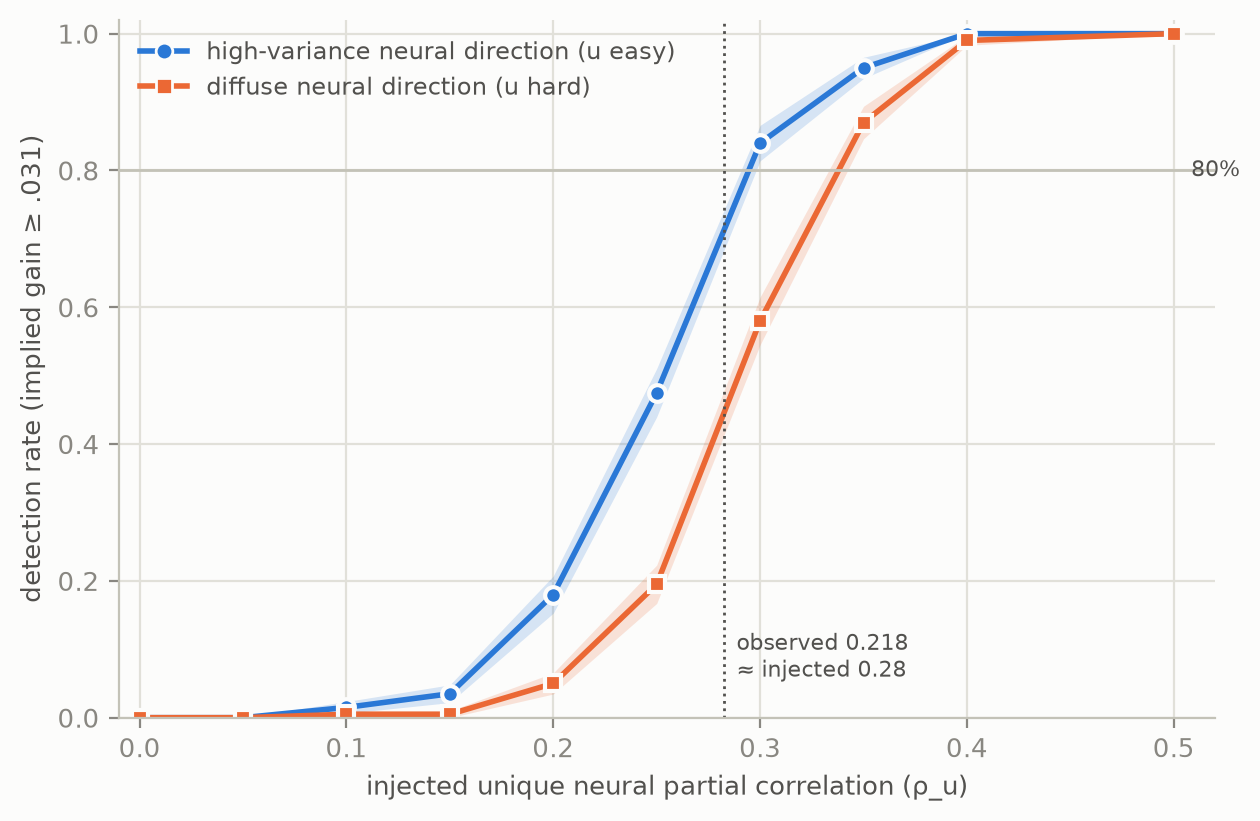}{\columnwidth}{3.6cm}
\caption{Positive control. Detection rate of the unique-contribution analysis as a function of the
injected neural-unique partial correlation, for a high-variance direction ($u_{\text{easy}}$) and a
diffuse one ($u_{\text{hard}}$); bands show $\pm1$ Monte Carlo SE. The observed partial (.218)
corresponds to an injected value of about .28, because estimates recover about three-quarters of an
injected signal.}
\label{fig:power}
\end{figure}

\paragraph{The analysis has adequate power.}
When no injected signal was there, the detection rule never fired (0 of 1,200 runs across settings). And it detected an injected neural unique partial of .30 in 80\% of simulations (Figure~\ref{fig:power}).
The threshold is .34 for a diffuse direction and .35 under the flexible budget. The pipeline also recovered about three-quarters of an injected signal, so the observed .218 corresponds to an injected
value of about .28 (mapping for the high-variance direction): a modest unique part, just below what 646 advertisements can confirm.

\paragraph{Combining the blocks does not help.}
Neural followed by content under the flexible budget which is the best arm, reaches .612. Its edge over
neural alone is +.023 (95\% CI [.001, .047], in 7 of 11 years, $p=.15$), and over content alone +.014
($p=.77$). Also we tried learned fusion networks which did not beat concatenation (Appendix~\ref{app:nonlin}). 
Under forward-only validation, content still adds nothing to the neural block ($+.007$ to $+.010$), while neural followed by content now improves on content alone ($+.030$ to $+.048$, $p = .027$); we report this as descriptive, not as an established advantage (Appendix~\ref{app:forward}). Because the combination does not improve on the neural block under either validation scheme, H3 is not
supported.

\subsection{H4: The signal is not localized}
\label{sec:h4}
A random 22-way partition of the cortical vertices also predicted as well as the anatomical Glasser atlas one: .584 versus .589, a difference of $-$.005 (95\% CI [$-$.015, .004], $p=.32$). Every system on its own, along with length and category, reaches .521 to .592, close to the full model's .589. Nineteen of 22 systems improve significantly over the controls (uncorrected for 22 tests). The three systems that do not are early, primary and ventral-stream visual cortex. Visual systems are the ones to carry the five smallest weights in the full model. Neighboring systems' intervals overlap heavily (Appendix G), and the fitted weights track each system's number of components ($\rho=.82$), so they say little about where the signal sits. To measure each system's contribution on equal footing, we gave every system the same four components (the full model's cap; $\rho=.589$) and divided the neural gain among the 22 systems using Shapley values (exploratory). No system was resolvably first: orbital and polar frontal cortex ranked first (7.6\% of the gain) but was statistically tied with every system except V1, which ranked last and contributed essentially none of the gain. This spread is consistent with whole-brain studies in which affective and evaluative states are carried by distributed patterns rather than single regions \citep{chang2015,kragel2016}, and with Super Bowl advertising work in which a brain-wide measure of neural reliability predicted audience preference \citep{dmochowski2014audience}.

In the pre-specified test, with decision rules and file hashes fixed before analysis, the value set predicts liking ($\rho=.583$, +.077 over the controls in 11 of 11 years). However, it ranks 383rd overall of 970 sets on raw $\rho$. Once column count is also accounted for, it is ordinary (detrended residual $-$.003, exact $p=.70$). Its unique contribution beyond content (.186) is typical of column-matched sets (.176 -.209). A parallel pre-specified test conducted on predicted subcortical responses ranked the nucleus accumbens last of seven structures, with no gain
over the controls ($-$.012, 4 of 11 years). Therefore, H4 is not supported.

\subsection{Richer summaries of the predicted response}

No richer summary improved on the whole-advertisement mean, whether segment levels, changes, curve shapes or derivatives, multi-region coordination states, or nonlinear second stages including kernels: every one tied or lost to the main neural model (Appendix~\ref{app:temporal}). A coordinated-state trajectory carried
liking-related signal that transferred to held-out years ($\rho=.164$, 8 of 11 years, $p=.003$), but it added nothing to the main model ($-$.002).
We also found a duration confound. When predicted time courses are resampled to a fixed number of
relative-time bins, then the derivative features become largely a measurement of advertisement length. For predicted subcortical responses, their correlation with length has a median $|r|$ of about .8, which
falls to .10--.18 at native 1\,Hz resolution. Raw counts of state events showed the same problem
($|r|=.65$ for the longest burst). The predicted response is smooth (lag-1 autocorrelation .72), so derivatives mostly isolate its noisy high-frequency part.

\section{Discussion}

\paragraph{Scanner-free pretesting is feasible.}
A model that is built on length, category and predicted cortical responses from brain encoding foundational models like TRIBE v2 ranked the advertisements of every unseen held out Super Bowl better than length and category alone, and placed about three in four
advertisements in the correct half of their year. No one was scanned and no viewing panel was recruited, so any number of candidate edits could be scored before airing. Here, length alone also came out as a strong predictor ($\rho=.466$), so any such model should be judged against length and category known beforehand,
which account for much of what richer models achieve. Length is also the least steady predictor and has weakened every year since 2021; the predicted-neural features added most in the years in which length was weakest, and the combined forecast was the steadiest of the models we compared (Section~5.1; descriptive, not pre-specified).

\paragraph{What the fMRI encoder adds.}
The results so far fit the view that, for this task and sample size, a predicted cortical response behaves
like one more reduction of its backbone features. Its brain-trained prior and the compression did not produce a detectable forecasting advantage. But this need not hold for every task: for video
memorability, predicted responses beat their visual backbone on one dataset and lost on another
\citep{rodrigues2026predicted}. Whether the encoder step helps is therefore a question to test thoroughly per task and the dataset, which is what our protocol is designed for. A team that already computes audio, video and language embeddings therefore has no demonstrated reason to add the encoder step. What the neural route offers here is a single, ready-made readout that forecasts as well as carefully reduced content, without separately assembling, matching and reducing three feature streams. Its gain over the controls was positive in all 11 years under leave-one-year-out for every specification that used its main per-system reduction (SD of the gain across years .052–.059).
Content's gain was also positive in 4 to 11 years depending on the stream and reduction (SD .058-.116). It matched the neural block's steadiness only under random projection. This was not pre-specified, so we report it descriptively, not as evidence that the neural readout carries more reliable information. The two blocks are not identical and each holds a small unique part the other misses. The neural part is larger than chance would produce, but these parts are too small to matter for forecasting. They imply gains of .01 -.03 in $\rho$, and combining the neural and content blocks did not improve on the neural block alone.

\paragraph{Reduction matters at least as much as representation.}
Content's accuracy varied more across reductions than the head-to-head gap ever did. Under flat PLS fits, the neural block degraded faster than content. A naive comparison here would have produced a clear winner in either direction, depending on which side received a better-regularized reduction.
Matching capacity shrank the neural block's small nominal lead from +.016 to +.004, and neither is significant.

\paragraph{Localization claims need more than weights.}
The atlas independent, diffused signal and the ordinary rank of the value set caution against reading predicted-neural forecasts as evidence of value signal coding. Inferring a process from a region
is a reverse inference \citep{poldrack2006can}. Here it is weaker still, because the stimuli responses are
predicted rather than measured using scanner, and the system-level features come from a supervised PLS step.

\begin{figure}[t]
\fbox{\begin{minipage}{0.95\columnwidth}\small
\textbf{Protocol for evaluating a predicted-neural readout}
\begin{enumerate}\setlength{\itemsep}{1pt}
\item Build the content baseline from the encoder's own input features, with its layer
  aggregation read from its configuration and checked against its extractor output; add no other
  modalities or encoders.
\item Pass both blocks through one pipeline, fitting every outcome-dependent step on training
  folds only.
\item Match capacity in several ways, including the neural pipeline's own structure applied to
  content.
\item Replace the atlas with random partitions before interpreting regions.
\item Fix region hypotheses and decision rules in advance; compare against all equal-sized sets.
\item Report effect sizes with confidence intervals, bound null results with equivalence
  intervals, and check unique-contribution tests against a positive control and a no-signal null.
\item Residualize duration, and derive temporal features at native resolution.
\end{enumerate}
\end{minipage}}
\end{figure}

\paragraph{Limitations.}
We have evaluated one encoder, one construction of its output, and one outcome i.e., rated liking from an opt-in panel, standardized within year. This result says nothing about other encoders, or about out of sample behavioral or market
outcomes.
The content baseline here was time-pooled. As noted in Section~\ref{sec:setup}, this could favor the neural side, if it favors at all; otherwise the content features are exactly the encoder's inputs.
We also accept that with 11 folds, only moderate differences can be detected, and the head-to-head comparison could be a less sensitive test. A tie here means this design cannot separate the representations within the bounds reported above; but it does not establish that they are equivalent. Folds here share most of their training data, so intervals and p-values are approximate. The positive control's simulated outcomes are somewhat less predictable than the real liking, so its thresholds are taken as approximate too.
Leave-one-year-out validation also trains on later years to predict earlier ones; a forward-only check, which trains on past years only, gives the same conclusions (Appendix~H). Because predicted responses in every system are read out from one shared encoder representation, the distributed pattern in Section \ref{sec:h4} may be partly inherited from the encoder rather than reflecting the brain. Finally, predicted responses inherit the temporal resolution of fMRI and the limits of the encoder's training data.

\section{Conclusion}
Scanner-free neuroforecasting works in a practical sense: a pretrained brain-encoding model's predicted cortical response improves forecasts of audience liking for advertisements from every
unseen year that we tested, without any scanning at prediction time. Against content features from the model's own backbones, under matched capacity, it ties: neither is ahead by more than about .06 in $\rho$. Each holds a small unique share of predictive information that the other misses but too small to improve forecasts when the two are combined, and the analysis would have detected a unique brain contribution of partial $r\approx.30$ with 80\% probability. Also, the signal does not localize to value-related cortex as per the neuroforecasting literature.
Predicted neural responses therefore, are best treated as a convenient, reliable reduction of their backbones unless shown otherwise. The protocol we use can show otherwise, for other encoders, outcomes and sample sizes, if the advantage is there.

\paragraph{Use of AI tools.} AI assistants were used to draft and edit text, and prepare figures. All analyses, numbers and text were checked by the authors, who take full responsibility for the content.

\bibliography{references}

\begin{thebibliography}{23}
\providecommand{\natexlab}[1]{#1}

\bibitem[{Assran et~al.(2025)}]{assran2025vjepa2}
Assran, M.; et~al. 2025.
\newblock {V-JEPA} 2: Self-supervised video models enable understanding,
  prediction and planning.
\newblock \emph{arXiv preprint arXiv:2506.09985}.

\bibitem[{Berns and Moore(2012)}]{berns2012neural}
Berns, G.~S.; and Moore, S.~E. 2012.
\newblock A neural predictor of cultural popularity.
\newblock \emph{Journal of Consumer Psychology}, 22(1): 154--160.

\bibitem[{Boksem and Smidts(2015)}]{boksem2015brain}
Boksem, M. A.~S.; and Smidts, A. 2015.
\newblock Brain responses to movie trailers predict individual preferences for
  movies and their population-wide commercial success.
\newblock \emph{Journal of Marketing Research}, 52(4): 482--492.

\bibitem[{Chang et~al.(2015)Chang, Gianaros, Manuck, Krishnan, and
  Wager}]{chang2015}
Chang, L.~J.; Gianaros, P.~J.; Manuck, S.~B.; Krishnan, A.; and Wager, T.~D.
  2015.
\newblock A Sensitive and Specific Neural Signature for Picture-Induced
  Negative Affect.
\newblock \emph{PLoS Biology}, 13(6): e1002180.

\bibitem[{d'Ascoli et~al.(2026{\natexlab{a}})d'Ascoli, Rapin, Benchetrit,
  Banville, and King}]{dascoli2025tribe}
d'Ascoli, S.; Rapin, J.; Benchetrit, Y.; Banville, H.; and King, J.-R.
  2026{\natexlab{a}}.
\newblock {TRIBE}: {TRImodal} Brain Encoder for Whole-Brain {fMRI} Response
  Prediction.
\newblock In \emph{The Fourteenth International Conference on Learning
  Representations (ICLR)}.

\bibitem[{d'Ascoli et~al.(2026{\natexlab{b}})d'Ascoli, Rapin, Benchetrit,
  Brooks, Begany, Raugel, Banville, and King}]{dascoli2026foundation}
d'Ascoli, S.; Rapin, J.; Benchetrit, Y.; Brooks, T.; Begany, K.; Raugel, J.;
  Banville, H.; and King, J.-R. 2026{\natexlab{b}}.
\newblock A foundation model of vision, audition, and language for in-silico
  neuroscience.
\newblock \emph{arXiv preprint arXiv:2605.04326}.

\bibitem[{Dmochowski et~al.(2014)Dmochowski, Bezdek, Abelson, Johnson,
  Schumacher, and Parra}]{dmochowski2014audience}
Dmochowski, J.~P.; Bezdek, M.~A.; Abelson, B.~P.; Johnson, J.~S.; Schumacher,
  E.~H.; and Parra, L.~C. 2014.
\newblock Audience preferences are predicted by temporal reliability of neural
  processing.
\newblock \emph{Nature Communications}, 5: 4567.

\bibitem[{Falk, Berkman, and Lieberman(2012)}]{falk2012neural}
Falk, E.~B.; Berkman, E.~T.; and Lieberman, M.~D. 2012.
\newblock From neural responses to population behavior: Neural focus group
  predicts population-level media effects.
\newblock \emph{Psychological Science}, 23(5): 439--445.

\bibitem[{Glasser et~al.(2016)Glasser, Coalson, Robinson, Hacker, Harwell,
  Yacoub, Ugurbil, Andersson, Beckmann, Jenkinson, Smith, and
  Van~Essen}]{glasser2016multi}
Glasser, M.~F.; Coalson, T.~S.; Robinson, E.~C.; Hacker, C.~D.; Harwell, J.;
  Yacoub, E.; Ugurbil, K.; Andersson, J.; Beckmann, C.~F.; Jenkinson, M.;
  Smith, S.~M.; and Van~Essen, D.~C. 2016.
\newblock A multi-modal parcellation of human cerebral cortex.
\newblock \emph{Nature}, 536(7615): 171--178.

\bibitem[{Grattafiori et~al.(2024)}]{grattafiori2024llama3}
Grattafiori, A.; et~al. 2024.
\newblock The {Llama} 3 herd of models.
\newblock \emph{arXiv preprint arXiv:2407.21783}.

\bibitem[{Knutson and Genevsky(2018)}]{knutson2018neuroforecasting}
Knutson, B.; and Genevsky, A. 2018.
\newblock Neuroforecasting aggregate choice.
\newblock \emph{Current Directions in Psychological Science}, 27(2): 110--115.

\bibitem[{Kragel and LaBar(2016)}]{kragel2016}
Kragel, P.~A.; and LaBar, K.~S. 2016.
\newblock Decoding the Nature of Emotion in the Brain.
\newblock \emph{Trends in Cognitive Sciences}, 20(6): 444--455.

\bibitem[{Lakens(2017)}]{lakens2017equivalence}
Lakens, D. 2017.
\newblock Equivalence tests: A practical primer for t tests, correlations, and
  meta-analyses.
\newblock \emph{Social Psychological and Personality Science}, 8(4): 355--362.

\bibitem[{Naselaris et~al.(2011)Naselaris, Kay, Nishimoto, and
  Gallant}]{naselaris2011encoding}
Naselaris, T.; Kay, K.~N.; Nishimoto, S.; and Gallant, J.~L. 2011.
\newblock Encoding and decoding in {fMRI}.
\newblock \emph{NeuroImage}, 56(2): 400--410.

\bibitem[{Poldrack(2006)}]{poldrack2006can}
Poldrack, R.~A. 2006.
\newblock Can cognitive processes be inferred from neuroimaging data?
\newblock \emph{Trends in Cognitive Sciences}, 10(2): 59--63.

\bibitem[{Rodrigues(2026)}]{rodrigues2026predicted}
Rodrigues, C. 2026.
\newblock Predicted Cortex Is Not a Domain-General Prior: A Matched-Control
  Audit of Brain-Encoding Features for Video Memorability.
\newblock \emph{arXiv preprint arXiv:2607.16292}.

\bibitem[{Sahu and Pandey(2026)}]{sahu2026tribereplay}
Sahu, B.; and Pandey, S. 2026.
\newblock A global predicted-fMRI drive signal from TRIBE does not predict
  YouTube replay heatmaps.
\newblock arXiv:2607.01400.

\bibitem[{Schrimpf et~al.(2021)Schrimpf, Blank, Tuckute, Kauf, Hosseini,
  Kanwisher, Tenenbaum, and Fedorenko}]{schrimpf2021neural}
Schrimpf, M.; Blank, I.~A.; Tuckute, G.; Kauf, C.; Hosseini, E.~A.; Kanwisher,
  N.; Tenenbaum, J.~B.; and Fedorenko, E. 2021.
\newblock The neural architecture of language: Integrative modeling converges
  on predictive processing.
\newblock \emph{Proceedings of the National Academy of Sciences}, 118(45):
  e2105646118.

\bibitem[{{Seamless Communication} et~al.(2023)}]{seamless2023}
{Seamless Communication}; et~al. 2023.
\newblock Seamless: Multilingual expressive and streaming speech translation.
\newblock \emph{arXiv preprint arXiv:2312.05187}.

\bibitem[{{USA TODAY}(2026)}]{admeter}
{USA TODAY}. 2026.
\newblock {USA TODAY} Ad Meter.
\newblock \url{https://admeter.usatoday.com}.
\newblock Super Bowl results 2016--2026; accessed October 2026.

\bibitem[{Venkatraman et~al.(2015)Venkatraman, Dimoka, Pavlou, Vo, Hampton,
  Bollinger, Hershfield, Ishihara, and Winer}]{venkatraman2015predicting}
Venkatraman, V.; Dimoka, A.; Pavlou, P.~A.; Vo, K.; Hampton, W.; Bollinger, B.;
  Hershfield, H.~E.; Ishihara, M.; and Winer, R.~S. 2015.
\newblock Predicting advertising success beyond traditional measures: New
  insights from neurophysiological methods and market response modeling.
\newblock \emph{Journal of Marketing Research}, 52(4): 436--452.

\bibitem[{Wold, Sj{\"o}str{\"o}m, and Eriksson(2001)}]{wold2001pls}
Wold, S.; Sj{\"o}str{\"o}m, M.; and Eriksson, L. 2001.
\newblock {PLS}-regression: A basic tool of chemometrics.
\newblock \emph{Chemometrics and Intelligent Laboratory Systems}, 58(2):
  109--130.

\bibitem[{Yamins et~al.(2014)Yamins, Hong, Cadieu, Solomon, Seibert, and
  DiCarlo}]{yamins2014performance}
Yamins, D. L.~K.; Hong, H.; Cadieu, C.~F.; Solomon, E.~A.; Seibert, D.; and
  DiCarlo, J.~J. 2014.
\newblock Performance-optimized hierarchical models predict neural responses in
  higher visual cortex.
\newblock \emph{Proceedings of the National Academy of Sciences}, 111(23):
  8619--8624.

\end{thebibliography}

\clearpage
\appendix
\section*{Appendix}

\section{Implementation details}
\label{app:impl}
\paragraph{Effective dimension.}
For each system in PLS, $\lambda_j$ are the squared singular values of the column-centered matrix of length-residualized and standardized, vertex values across training year advertisements. Every system has at least three vertices. All features are standardized within training statistics.

\paragraph{Content streams.}
Audio and video features were deduplicated over repeated chunks and then truncated to two samples per second of true duration. Text is restricted to words within the advertisement's true length which is same as the cut used for the predicted responses. Inner cross-validation selected about 2 audio, 3 video and 2 text components, under the flexible budget, against 4/2/4 under
$k\le4$.

\paragraph{Robustness to an earlier content construction.}
Another version of content baseline averaged two single backbone layers (omitting the top quarter of each backbone) and then used a separate Whisper transcript which was embedded in one pass (5,504
dimensions). It also gave the same verdicts: content .574 ($k\le4$) and .600 (CV), and no significant head-to-head difference. Only the nominal lean differed, tilting slightly toward content.

\paragraph{Supervised versus unsupervised reduction.}
Replacing per-system PLS with PCA under the same component rule was also tried which gave .555 against .576 for
neural features plus length (+.021, 95\% CI [.003, .041], 7 of 11 years, $p=.083$). PLS is nominally better but not significantly so; we keep it for continuity with the main pipeline.


\section{Capacity-matching details}
\label{app:capacity}
\begin{table*}[htbp]
\centering\small
\setlength{\tabcolsep}{5pt}
\begin{tabular}{@{}lrcccc@{}}
\toprule
Content reduction & Cols & $\rho_C$ & N$-$C, 95\% CI, $p$ & N$-$C, 90\% CI & Partials N / C \\
\midrule
Per-stream, $k\le4$ & 10 & .574 & +.016 [$-$.028, .059], .41 & [$-$.022, .052] & .218 / .173 \\
Per-stream, CV & $\approx$7 & .598 & $-$.009 [$-$.056, .041], .83 & [$-$.048, .033] & .154 / .225 \\
22-group PLS & 88 & .586 & +.004 [$-$.049, .058], .90 & [$-$.041, .049] & .194 / .192 \\
Random projection & 68 & .580 & +.010 [$-$.017, .040], .97 & [$-$.014, .036] & .187 / .158 \\
Flat PLS, 69 & 69 & .518 & +.072 [.013, .126], .067 & [.022, .120] & .257 / .206 \\
Flat PLS, 4 (both blocks) & 4 & .599 & $-$.012 [$-$.067, .044], .77 & [$-$.057, .035] & -- \\
\bottomrule
\end{tabular}
\caption{Head-to-head difference (neural minus content) and unique partials under each content reduction. The neural block scores .589 throughout (.587 in the flat 4-component row). The 90\%
intervals bound the largest advantage either side could plausibly have. Content gains over the controls: 22-group +.080 (95\% CI [.020, .150], $p=.054$); random projection +.074 ([.045, .110],
11 of 11 years, $p=.001$); flat 69 +.012 ([$-$.050, .089], $p=.97$). The neural partial is largest against flat 69-component PLS, the one content reduction that does not improve on the controls.}
\end{table*}

Across 20 individually scored 22-group partitions, the content gain over the controls is
$+.074\pm.006$. The neural partial is $.206\pm.006$ and the content partial $.183\pm.014$.

Under the identical arbitrary 22-group reduction (a random vertex partition for neural, random
dimension groups for content), mean gains are similar (+.077 versus +.080). The neural gain varies
less from year to year (SD .052 versus .116). Under random projection, content is as steady as the
neural block (SD .058, 11 of 11 years). This was not a pre-specified test.

\section{Fusion and nonlinear second stages}
\label{app:nonlin}
Learned fusion arms were compared with linear concatenation of the two blocks, with each block first reduced to 256 principal components which were fitted on training years (concatenation .584; neural alone .576, content alone .582 in this set-up). The arms were shared-space alignment, alignment plus unique parts, a joint MLP and a 10-seed MLP ensemble; all fell below concatenation ($-$.045 to $-$.015).
On the neural features, an RBF-SVR lost .030 while a linear SVR lost only .007, so the cost comes from the curved decision surface. Eight theory-motivated region-pair interactions, in three functional forms, performed no better than count-matched random
pairs (all within $\pm$.003 of the linear model). Also, random forests lost in all 10 specifications ($-$.029 to $-$.077).

\section{Temporal summaries}
\label{app:temporal}
Each summary replaced the time average that we had done initially and was then passed through the unchanged pipeline. It was compared against neural plus length (.576). Re-averaging the 20-bin resampled tensor reproduced .576 exactly, so the resampling itself costs nothing.
\begin{itemize}
  \item \textbf{Segment levels:} early, middle and late segments scored .525, .536 and .550.
    Adding them to the mean gave +.005 (6 of 11 years, $p=.63$).
  \item \textbf{Changes between segments:} .470--.496.
  \item \textbf{Curve shape:} statistics preserved accuracy in proportion to how closely they track the mean. Area under the curve scored .571, while timing statistics were the worst family
    ($-$.094).
  \item \textbf{Derivatives:} all at or below length alone, except when combined with the level.
\end{itemize}

\section{Classification and per-year results}
\label{app:perfold}
Pooled across advertisements of 11 years, accuracy is 74.1\% (precision 75.5\%, recall 73.9\%).
Regression followed by a median threshold matched dedicated binary head: AUC .798 versus .793 for logistic regression and
.791 for an RBF-SVM. When the model skips on the advertisements nearest the middle of its own ranking,
which the model is less confident on, accuracy rises monotonically: 74.1\% at full coverage and 84.1\% at 40\% coverage, with each estimate $\pm$ about 5 points. Per-year $\rho$ of the full model ranges from .455 (2016) to .668 (2021); 9 of 11 years reach 70\% accuracy or more.

\section{Positive-control details}
\label{app:posctrl}
\paragraph{Constructing the planted signal.}
We take the top 50 principal components of the length-residualized neural features and then regress each on the top $K$ content components ($K=50$; 20 and 100 for sensitivity), length, category,
year and $\hat y_{BC}$. A principal component analysis of the residuals gives two versions of $u$: the first component ($u_{\text{easy}}$), and a fixed random mix of components 1 to 10
($u_{\text{hard}}$). Each version carries 20 to 22\% of the neural feature variance, is exactly uncorrelated with every regressor, and correlates at most .04 with real liking. Outcomes are
$\tilde y = a\,\hat y_{BC}+\lambda u+\sigma\varepsilon$ with $a=.589$, $\sigma=\sqrt{1-a^2}$ and
$\lambda=\sigma\rho_u/\sqrt{1-\rho_u^2}$, standardized within year.

\paragraph{Results.}
In the main setting, detection was 0\% at $\rho_u\le.05$, then 18.0\%, 47.5\%, 84.0\%, 95.0\% and
100\% at $\rho_u=.20$, .25, .30, .35 and .40. Estimated partials were .153, .190, .233, .266 and
.307 at those levels. The head-to-head comparison detected the same signals far less often: 5.0\%, 14.5\%, 22.0\%, 41.0\% and 63.0\%. The false-positive rate was 0\% in every tried setting.

\begin{table}[htbp]
\centering\footnotesize
\begin{tabular}{@{}lcc@{}}
\toprule
Setting & $\text{MDE}_{80}$ & $\text{MDE}_{50}$ \\
\midrule
$u_{\text{easy}}$, $K=50$, $k\le4$ (main) & .295 & .253 \\
$u_{\text{hard}}$, $K=50$, $k\le4$ & .338 & .290 \\
$u_{\text{easy}}$, $K=20$ & .300 & .250 \\
$u_{\text{easy}}$, $K=100$ & $>$.30$^\dagger$ & .253 \\
$u_{\text{easy}}$, $K=50$, flexible budget & .349 & .280 \\
\bottomrule
\end{tabular}
\caption{Minimum detectable unique partial (80\% and 50\% detection). $^\dagger$Run only at
$\rho_u\in\{0,.20,.30\}$; detection at .30 (77.5\%) is within Monte Carlo error of the main setting (84.0\%).}
\end{table}

\paragraph{Caveats.}
The simulated outcomes are somewhat less predictable than real liking (controls-plus-content
$\rho\approx.47$ against .57), so thresholds and the no-signal null are approximate. A content-side version, with the planted signal in content directions not shared with the neural features, was
uninformative. That direction carries only 7\% of the content variance, and the per-stream reduction discards most of it, so we make no claim about the content side's power.

\section{Single-system models}
\label{app:systems}
Table~\ref{tab:systems} lists each system alone with length and category; the per-system rule
and the uncapped variant are described in its caption.

\begin{table}[htbp]
\centering\scriptsize
\setlength{\tabcolsep}{2.2pt}
\begin{tabular}{@{}rlrccl@{}}
\toprule
\# & System & Vert. & $k$ & $\rho$ & Gain [95\% CI] (yrs) \\
\midrule
1 & Premotor & 783 & 4 & .592 & +.086 [.063, .114] (11) \\
2 & Inferior parietal & 1585 & 4 & .584 & +.078 [.053, .107] (11) \\
3 & Insular / frontal opercular & 1045 & 4 & .583 & +.077 [.051, .104] (10) \\
4 & Lateral temporal & 1159 & 4 & .582 & +.076 [.048, .108] (11) \\
5 & Posterior cingulate & 1267 & 3.9 & .581 & +.075 [.052, .099] (10) \\
6 & Medial temporal & 627 & 3.3 & .581 & +.074 [.045, .106] (11) \\
7 & Ant.\ cingulate / medial PFC & 1041 & 4 & .579 & +.072 [.043, .102] (10) \\
8 & Orbital / polar frontal & 940 & 4 & .578 & +.072 [.040, .108] (10) \\
9 & Posterior opercular & 487 & 3 & .576 & +.070 [.046, .096] (10) \\
10 & Dorsolateral prefrontal & 1390 & 4 & .572 & +.066 [.042, .093] (11) \\
11 & Inferior frontal & 612 & 3 & .570 & +.064 [.038, .094] (11) \\
12 & Superior parietal & 1052 & 3 & .565 & +.059 [.034, .086] (10) \\
13 & Paracentral / mid cingulate & 993 & 3 & .564 & +.058 [.041, .075] (11) \\
14 & Auditory association & 728 & 2 & .558 & +.052 [.035, .067] (10) \\
15 & MT+ complex & 436 & 2 & .557 & +.051 [.027, .078] (10) \\
16 & Somatosensory / motor & 1653 & 3.1 & .553 & +.047 [.025, .071] (10) \\
17 & Early auditory & 367 & 2 & .551 & +.045 [.024, .066] (10) \\
18 & Dorsal stream visual & 343 & 2 & .547 & +.041 [.012, .072] (9) \\
19 & Temporo-parieto-occipital jct. & 506 & 2 & .538 & +.032 [.014, .054] (9) \\
20 & Early visual$^*$ & 805 & 3 & .534 & +.028 [$-$.001, .060] (7) \\
21 & Primary visual (V1)$^*$ & 523 & 2.9 & .531 & +.024 [$-$.003, .051] (7) \\
22 & Ventral stream visual$^*$ & 400 & 2 & .521 & +.015 [$-$.008, .038] (8) \\
\bottomrule
\end{tabular}
\caption{Each system alone with length and category (controls .506), using the main component
rule recomputed per fold. $^*$Not significant (Wilcoxon $p\ge.05$); all other systems $p\le.032$.
With each system's components chosen by inner cross-validation and no cap, all systems fall between
.553 and .599 and none is clearly best.}
\label{tab:systems}
\end{table}

\section{Forward-only validation}
\label{app:forward}

Leave-one-year-out trains on later years to predict earlier ones. As a
robustness check, we therefore also predicted each year only from the
years before it (expanding window). The first test year is 2018, the
first with two training years; training sets grow from 125 advertisements
(2016--2017) to 592 (2016--2025), and 521 advertisements are tested in
all. Every outcome-dependent step (length slopes, category coefficients,
PLS directions and component counts) is refitted on the past years of
each fold; the pipeline is otherwise unchanged. Run as leave-one-year-out,
the same code reproduces the 2026 fold of the main analysis exactly.
This check was not pre-specified.

Table~\ref{tab:forward} gives the results. The neural gain over the controls is the same as under leave-one-year-out on the same test years
($+.091$ against $+.092$), and the only year without a gain is 2018,
trained on two Super Bowls ($-.005$). Both blocks lose accuracy with
smaller training sets, content slightly more ($-.036$ to $-.038$ against $-.029$
in $\rho$ on the same years), so the neural block is nominally further
ahead than in the main analysis. The head-to-head difference is still
not significant under either budget. Neural followed by content does
not improve on neural alone, but now improves on content alone
($p = .027$ under both budgets), against $p = .10$ ($k \le 4$) and
$p = .77$ (flexible budget) under leave-one-year-out.

\begin{table}[t]
\centering
\small
\setlength{\tabcolsep}{4pt}
\begin{tabular}{lcccl}
\toprule
Model & $\rho$ & AUC & Acc. & $\Delta\rho$ vs.\ controls (yrs), $p$ \\
\midrule
Controls (length + category)    & .485 & .746 & 67.2 & -- \\
+ predicted-neural          & .576 & .800 & 73.7 & $+.091$ (8/9), .008 \\
+ content, $k \le 4$        & .535 & .779 & 69.6 & $+.049$ (7/9), .13 \\
+ content, CV               & .557 & .781 & 70.3 & $+.071$ (8/9), .020 \\
+ neural $\rightarrow$ content, CV & .587 & .803 & 74.9 & $+.101$ \\
\midrule
\multicolumn{5}{l}{Neural $-$ content (95\% CI; 90\% CI; years ahead; $p$)} \\
\quad $k \le 4$ & \multicolumn{4}{l}{$+.042$ [$-.007$, .076]; [.003, .073]; 7/9; .16} \\
\quad CV        & \multicolumn{4}{l}{$+.019$ [$-.029$, .063]; [$-.021$, .056]; 6/9; .25} \\
\multicolumn{5}{l}{Neural $\rightarrow$ content $-$ neural} \\
\quad $k \le 4$ / CV & \multicolumn{4}{l}{$+.007$ ($p = .82$) / $+.010$ ($p = .65$)} \\
\multicolumn{5}{l}{Neural $\rightarrow$ content $-$ content} \\
\quad $k \le 4$ / CV & \multicolumn{4}{l}{$+.048$ ($p = .027$) / $+.030$ ($p = .027$)} \\
\bottomrule
\end{tabular}
\caption{Forward-only validation: each test year (2018--2026) is predicted from earlier years only. Means over 9 test years; accuracy is the percentage of advertisements placed in the correct half of their year. With at least three training years (2019--2026) the neural gain is $+.103$ (95\% CI [.069, .138], 8 of 8 years, $p = .008$, the smallest attainable with 8 folds).}
\label{tab:forward}
\end{table}

\end{document}